\documentclass[runningheads]{llncs}

\usepackage{graphicx}
\usepackage{booktabs}
\usepackage{amsmath}
\usepackage{amssymb}
\usepackage{arydshln}
\usepackage{hyperref}
\usepackage{paralist}
\usepackage[nospace]{cite}
\usepackage[super]{nth}
\usepackage{capt-of}

\begin{document}

\title{Searching Places in Historical Photo Archives by Fusing Complementary Visual Features}

\author{Ratan Sebastian\inst{1,2} \and
Eric M\"uller-Budack\inst{1} \and
Anett Hoppe\inst{3,4,1} \and
Ralph Ewerth\inst{3,4,1,2}}
\institute{TIB -- Leibniz Information Centre for Science and Technology, Hannover, Germany
\and L3S Research Center, Hannover, Germany
\and Marburg University, Marburg, Germany
\and Hessian Center for AI (hessian.AI), Darmstadt, Germany}
\titlerunning{Searching Places in Historical Photo Archives}
\authorrunning{R. Sebastian et al.}

\maketitle

\begin{abstract}
Finding other photographs of the same building or place in historical archives supports metadata enrichment and search.
This is usually treated as instance-level image retrieval and solved with a single model which generates an image embedding trained to match the same place across viewpoints.
However, it remains unclear how well such approaches perform on historical photo collections.
We hypothesise that deep neural networks trained on related tasks have learned complementary features for this retrieval task.
In this paper, we therefore investigate models for visual place recognition, geolocation and general image representation and propose two methods of fusing these models to combine their strengths: reciprocal rank fusion and distillation.
We also suggest a fine-tuning approach that uses synthetically aged images for domain adaptation.
The experimental results show that instance-retrieval models indeed perform significantly worse on four historical photo archives~(mean average precision, mAP, below 0.70) compared to contemporary image retrieval benchmarks~(mAP typically above 0.85). The combination of complementary models using reciprocal rank fusion performs best and improves over the strongest single model on all four benchmarks by 1.6 to 2.2 mAP points.
These results give first insights into the complementary strengths of different model types for instance-level place retrieval in historical photo archives.

\end{abstract}

\section{Introduction}

Digitised photos in historical collections potentially depict the same \textit{place}, such as a church, town hall or square, many times, but often lack corresponding metadata to identify them~\cite{late2024imagesearching}.
Archivists trying to enrich metadata and researchers searching for other images of a depicted place currently have no way to retrieve them using the catalogue, and must instead browse or manually trace catalogue numbers between images known to belong together~\cite{late2024imagesearching}.
As a computer vision problem this is instance-level place retrieval: given a query photograph of a place, retrieve other images of the same place.

% Related Work & Limitations
In the retrieval literature this problem is solved with global descriptors such as GeM (Generalized Mean pooling)~\cite{radenovic2018gem} or SuperGlobal~\cite{shao2023superglobal}, trained on large-scale landmark image collections and evaluated on benchmarks such as rOxford/rParis~\cite{radenovic2018revisiting}.
These methods have not been evaluated on historical photo archives, where performance may suffer. Their images are digitised from faded, scratched prints, and the same building might be photographed from several viewpoints decades apart.
Features trained for neighbouring categories of tasks such as visual place recognition~(VPR), geolocation and even foundation vision models might extract features that help in this context.
For instance, VPR models are designed to match fine-grained features of a place photographed from different viewpoints, lighting and seasonal conditions~\cite{alibey2024boq,izquierdo2024salad}.
Geolocation models need to learn unique place representations to predict coordinates from a photograph~\cite{cepeda2023geoclip,jia2024g3}.
Foundation vision models~\cite{dinov3} produce general-purpose embeddings that may capture scene structure and object semantics useful for place matching.
All of these are also evaluated on modern benchmarks~\cite{arandjelovic2016netvlad,warburg2020mapillary,vo2017revisiting} and performance both alone and relative to each other on place search in historical archives is unclear.

In this paper, we investigate how the features from each category perform on historical place retrieval, and whether their capabilities are complementary, such that features from one category lead to retrieval of photographs that those from another miss.
% In this paper, we investigate how well retrieval works with features from each category and whether they are complementary i.e. whether retrieval with features from one model finds images features from another miss.
We then evaluate two fusion strategies based on \emph{reciprocal rank fusion}~\cite{cormack2009rrf} and \emph{distillation}~\cite{park2019rkd} to assess if they improve retrieval performance.
We also consider model adaptation through fine-tuning on modern photographs of the same types of places and synthetically aged versions of the same.
% but since we could not find a large enough in-domain labelled dataset, we consider two options: one is to fine-tune on modern photographs of the same kind of places that are depicted in our benchmarks and the second is to fine-tune on those same photographs style-transferred to mimic historical degradation.
%
% In summary,
% this paper asks three questions:
% \begin{inparaenum}[(1)]
% \item Do models from the four categories discussed above have complementary strengths in searching historical photo archives for places?
% \item Can we combine the strengths of these models into a single system?
% \item Does fine-tuning these models with and without synthetic ageing lead to better retrieval?
% \end{inparaenum}
%
We contribute \begin{inparaenum}[(1)]
\item an analysis of the rankings generated by state-of-the-art models trained for various tasks on four historical photographic archives, showing that they fail on different queries;
\item a test of synthetic historical ageing as a fine-tuning augmentation, showing that it does not lead to better retrieval and
\item an evaluation of two ways to combine the four models into a single system that combines the strengths of each model: reciprocal rank fusion and distillation showing that the former reliably improves retrieval performance on each archive.
\end{inparaenum}

The rest of the paper formally lays out the task definition and modelling decisions~(Section~\ref{sec:approach}). Section~\ref{sec:setup_and_results} describes our experimental setup, including datasets, models and baselines, and results on both complementarity and fusion. Section~\ref{sec:conclusion} summarises the paper and presents potential directions for future research.

\section{Historical Place Instance Retrieval}
\label{sec:approach}
% ERIC
This section defines the task, an approach to exploit the complementarity of models trained for related tasks, and our strategies for domain adaptation.

\paragraph{Task Definition}
\label{sec:methodology-task}
Given a collection of photographs $I = \{i_1, \dots, i_n\}$ and a query $q \in I$, the goal is to rank the remaining images $I \setminus \{q\}$ by a similarity score $s(q, i) = \mathrm{sim}(f(q), f(i))$, where $f(\cdot)$ is an image embedding function.
We follow the relevance criteria from
% Weyand et al.~\cite{weyand2020gldv2}~
Google Landmarks Dataset V2~\cite{weyand2020gldv2}
and consider images as relevant when they show the same physical place regardless of viewpoint.

\paragraph{Model Ensemble.}
\label{sec:methodology-models}
We use one state-of-the-art model from the following categories, that we theorise are complementary, to create feature embeddings ($f(\cdot)$) that we then use for retrieval using cosine similarity.
(1)~\emph{Instance retrieval models}~(e.g.,~\cite{radenovic2018gem,shao2023superglobal}) focus on the distinctive parts of a building or object, so it can be matched across viewpoint and lighting change, rather than describing the whole image indiscriminately.
(2)~Models for \emph{visual place recognition}~(VPR, e.g.,~\cite{alibey2024boq,izquierdo2024salad}) are trained to model changes in places, such as viewpoint, weather, season and lighting, by emphasising persistent structure and discarding transient content (vehicles, pedestrians).
(3)~\emph{Geolocation estimation}~(e.g.,~\cite{cepeda2023geoclip,jia2024g3}) is trained to capture region-specific cues such as architecture and street furniture in urban scenes, or vegetation and interior style in natural and indoor scenes~\cite{mullerbudack2018geolocation}.
(4)~\emph{Foundation models}~\cite{dinov3,radford2021clip} produce general-purpose features by training on large-scale datasets with self- or language-supervised objectives.

\paragraph{Fusion Strategies.}
We consider the following two strategies to fuse complementary model strengths:
(1)~\textit{Reciprocal rank fusion~(RRF)}~\cite{cormack2009rrf} sums a weighted reciprocal-rank score for each image across the rankings produced by the four models, using rank position alone~(avoiding the problem of calibrating similarity scores).
Thus, an image that only one or two models rank highly still rises in the combined ranking, which helps when the models fail on different queries.
This approach was effective in landmark retrieval competitions~\cite{jeon2020glr1st} and VPR~\cite{hausler2021complementary}.
Although ranking using all models is required, real-time inference is possible with parallel processing and the four relatively lightweight models selected in Section~\ref{sec:exp-setup}.
(2)~\textit{Distillation} trains a student model to match how similar several  teacher models judge each pair of images in a batch, rather than mimicking any teacher's raw output directly~\cite{park2019rkd}.
Because the student learns from all teachers' similarity judgments at once, it can end up more accurate than any individual teacher, capturing their complementary information in one model that is cheaper to deploy than running all four.
Closest to our setting, \textit{Whiten-MTD}~\cite{ma2024whitenmtd} distils several landmark-retrieval teachers into one student.

\paragraph{Domain Adaptation}
\label{sec:methodology-finetuning}
Since general-purpose models as well as models trained for VPR, geolocation estimation, and instance retrieval are not specifically trained on data that resembles our historical archives, domain adaptation can help to improve performance. However, to the best of our knowledge, no large-scale dataset of historical photographs covering a wide range of places exists for fine-tuning.
We therefore consider two proxies to adapt the trainable models to the task.
(1)~The first fine-tunes a model on datasets covering modern photographs of similar heritage places, so that it learns the visual features characteristic of these places.
(2)~The second augments the same datasets with a style-transfer transformation~\cite{iwanowski2026oldify} that mimics the degradations of historical photography~(fading, scratches, vignetting and related artefacts), testing whether exposing a model to synthetic degradation during training helps it generalise to historical images.

\section{Experimental Setup and Results}
\label{sec:setup_and_results}
This section introduces the experimental setup~(Section~\ref{sec:exp-setup}) and compares individual models for historical place retrieval to our proposed solution~(Section~\ref{sec:results}).
%Code, models and dataset will be released with publication.

\subsection{Experimental Setup}
\label{sec:exp-setup}

\paragraph{Benchmark Datasets}
We use four historical photographic collections to ensure that findings are not artefacts of a single collection.\footnote{Identifiers, links, place labels and splits for all datasets: \url{https://github.com/rxvl-d/historical-place-retrieval-data}}
Both \emph{Sagarra}~\cite{sagarra2024} and \emph{SalvanyBuildings}~\cite{salvany} contain photos from Catalonia from a single photographer (Josep Maria Sagarra and Josep Salvany i Blanch, respectively) from the early \nth{20} century.
\emph{Sagarra} contains 58 places, 356 images and a median of three images per place and \emph{SalvanyBuildings}: 26 places, 176 images, a median of four images per place.
\emph{FAIRPhotos}~\cite{vanwissen2024} contains Dutch press photography from the same time period mostly containing interior shots of people in landmark buildings (135 places, 610 images, median three per place).
\emph{GermanColonial} draws from the Image Archive from Colonial Contexts~\cite{vabiko}, and consists mostly of building exteriors in German colonies from the late \nth{19} to early \nth{20} centuries (94 places, 346 images, median two per place).
Of the four archives, it shows a greater range of degradation since it covers a longer time period and varied photographers and provenance chains.

\paragraph{Baseline Models}
We evaluate four baseline models, one representing each category described in Section~\ref{sec:approach}.
For instance retrieval, we used \textit{SuperGlobal}~\cite{shao2023superglobal}, for which we used the released weights in their multi-scale, no-reranking configuration.
For self-supervised foundation models, we used \textit{DINOv3}~\cite{dinov3}, for which we used the released \texttt{facebook/dinov3-vits16-pretrain-lvd1689m} checkpoint and its CLS token as the image descriptor.
For visual place recognition, we used \textit{SALAD}~\cite{izquierdo2024salad}, for which we used its released weights, feeding it images at their published input resolution.
For geolocation estimation, we used \textit{GeoCLIP}~\cite{cepeda2023geoclip}, for which we used the released weights and used the post-MLP embedding.

\paragraph{Metrics}
We report \emph{mAP} as our primary measure of retrieval performance following prior work~\cite{radenovic2018revisiting,weyand2020gldv2}.
We also report a \emph{failure recovery rate}, i.e., the percentage of queries for which the top result is irrelevant according to that model but is relevant according to at least one other model.
This helps us see how complementary the model categories are.
A high failure recovery rate means that using a different model has a chance of retrieving the relevant result.
% Formally, for a dataset with query set $Q$ and models $\mathcal{M} = \{m_i\}$, let $\mathrm{fail}_m(q) \in \{0,1\}$ be 1 if model $m$'s top result for query $q$ is irrelevant, and let $\mathrm{recovered}_m(q) \in \{0,1\}$ be 1 if at least one model in $\mathcal{M} - \{m\}$ ranks a relevant image first for $q$.
% The failure recovery rate for model $m$ is
% \begin{equation}
% R_m = \frac{\sum_{q \in Q} \mathrm{fail}_m(q) \cdot \mathrm{recovered}_m(q)}{\sum_{q \in Q} \mathrm{fail}_m(q)}.
% \end{equation}

%

%
\paragraph{Fusion Strategies.} To train the reciprocal rank fusion (RRF) we use an 80/20 train/validation split with all fine-tuning on train and hyperparameter search on validation.
The four ranked lists are combined by RRF ($k=60$) with one weight per model, and the weights are grid-searched to maximise mAP on the held-out 20\%~\cite{cormack2009rrf}.
The best fusion weights were SuperGlobal: 1, DINOv3: 0.25, GeoCLIP: 0.25 and SALAD: 0.
For distillation, a DINOv3 student, chosen as a foundation model meant to be adapted for downstream tasks, is fine-tuned with the same loss on place labels plus a relational term that matches the batch's cosine similarity matrix to those of frozen, pre-computed teachers~\cite{park2019rkd}.
The teachers are SuperGlobal (zero-shot or fine-tuned) and zero-shot GeoCLIP.
SALAD is dropped since its fusion weight is 0.
We also force mined disagreement pairs (queries the zero-shot student gets wrong and a teacher gets right) into 30\% of batches, inspired by previous work~\cite{radenovic2018gem}, with the distillation weight set to 3.

\paragraph{Domain Adaptation.}
We collect a dataset from Wikidata for fine-tuning models in our experiments.
\emph{wikidata-heritage} consists of modern photographs of heritage buildings (church, city hall, windmill, etc.), with building types chosen iteratively to match the religious, administrative and economically important buildings in our four archives.
We restrict it to places with $<12$ incoming Wikipedia links, so that we train on relatively unpopular locations that are less prone to memorisation, leaving 6{,}612 places and 34{,}147 images.
SuperGlobal, DINOv3 and SALAD are fine-tuned on \emph{wikidata-heritage} using MultiSimilarity loss~\cite{wang2019multisimilarity}, unfreezing the last backbone stage and pooling head~(the last two transformer blocks for DINOv3).
GeoCLIP is not fine-tuned due to a lack of co-ordinates in this dataset.
For the fusion strategies, we re-implement the OLDIFY pipeline of~\cite{iwanowski2026oldify} including border replication, Gaussian and impulse noise, vignetting, scratches, blur, gamma, perspective warp, paper texture, light leak, sepia to greyscale and generate one aged variant of every training image in \emph{wikidata-heritage}.

\subsection{Results}
\label{sec:results}

\begin{table}[t]
\centering
\begin{minipage}[c]{0.60\textwidth}
\centering
\captionof{table}{mAP and failure recovery rate~($R_m$, \%) per dataset~(FAIRP. = FAIR\-Photos, Salv.B. = Salvany\-Buildings, Ger.C. = German\-Colonial). SG = Super\-Global, ZS = zero-shot, FT = fine-tuned with Wikidata-heritage, FT-Age = fine-tuned with OLDIFY-aged data.}
\label{tab:main}
\scriptsize\setlength{\tabcolsep}{1.5pt}
\begin{tabular}{lcccccccc}
\toprule
 & \multicolumn{2}{c}{Sagarra} & \multicolumn{2}{c}{FAIRP.} & \multicolumn{2}{c}{Salv.B.} & \multicolumn{2}{c}{Ger.C.} \\
\cmidrule(lr){2-3} \cmidrule(lr){4-5} \cmidrule(lr){6-7} \cmidrule(lr){8-9}
 & mAP & $R_m$ & mAP & $R_m$ & mAP & $R_m$ & mAP & $R_m$ \\
\midrule
SG ZS     & 56.04 & 57 & 69.12 & 48 & 29.15 & 25 & 64.18 & 51 \\
SG FT     & 57.85 & 59 & 68.25 & 47 & 29.22 & 32 & 63.94 & 57 \\
DINOv3 ZS & 51.53 & 67 & 63.67 & 60 & 25.29 & 34 & 60.58 & 56 \\
DINOv3 FT & 56.21 & 63 & 66.55 & 53 & 27.90 & 32 & 65.69 & 48 \\
SALAD ZS  & 53.29 & 65 & 61.82 & 57 & 28.44 & 32 & 55.14 & 62 \\
SALAD FT  & 50.42 & 74 & 55.58 & 75 & 26.96 & 42 & 55.32 & 69 \\
GeoCLIP   & 53.73 & 78 & 66.29 & 59 & 26.85 & 37 & 51.44 & 72 \\
\midrule
RRF ZS    & 57.80 & -- & 71.86 & -- & 30.21 & -- & 66.49 & -- \\
RRF FT    & 59.77 & -- & 70.76 & -- & 31.01 & -- & 67.91 & -- \\
RRF FT-Age & 59.59 & -- & 71.07 & -- & 31.69 & -- & 67.89 & -- \\
\midrule
Distill. ZS & 55.86 & -- & 68.50 & -- & 29.09 & -- & 69.21 & -- \\
Distill. FT & 56.02 & -- & 68.63 & -- & 29.15 & -- & 69.13 & -- \\
Distill. FT-Age & 57.51 & -- & 68.97 & -- & 29.48 & -- & 67.81 & -- \\
\bottomrule
\end{tabular}
\end{minipage}\hfill
\begin{minipage}[c]{0.37\textwidth}
\centering
\includegraphics[width=\linewidth]{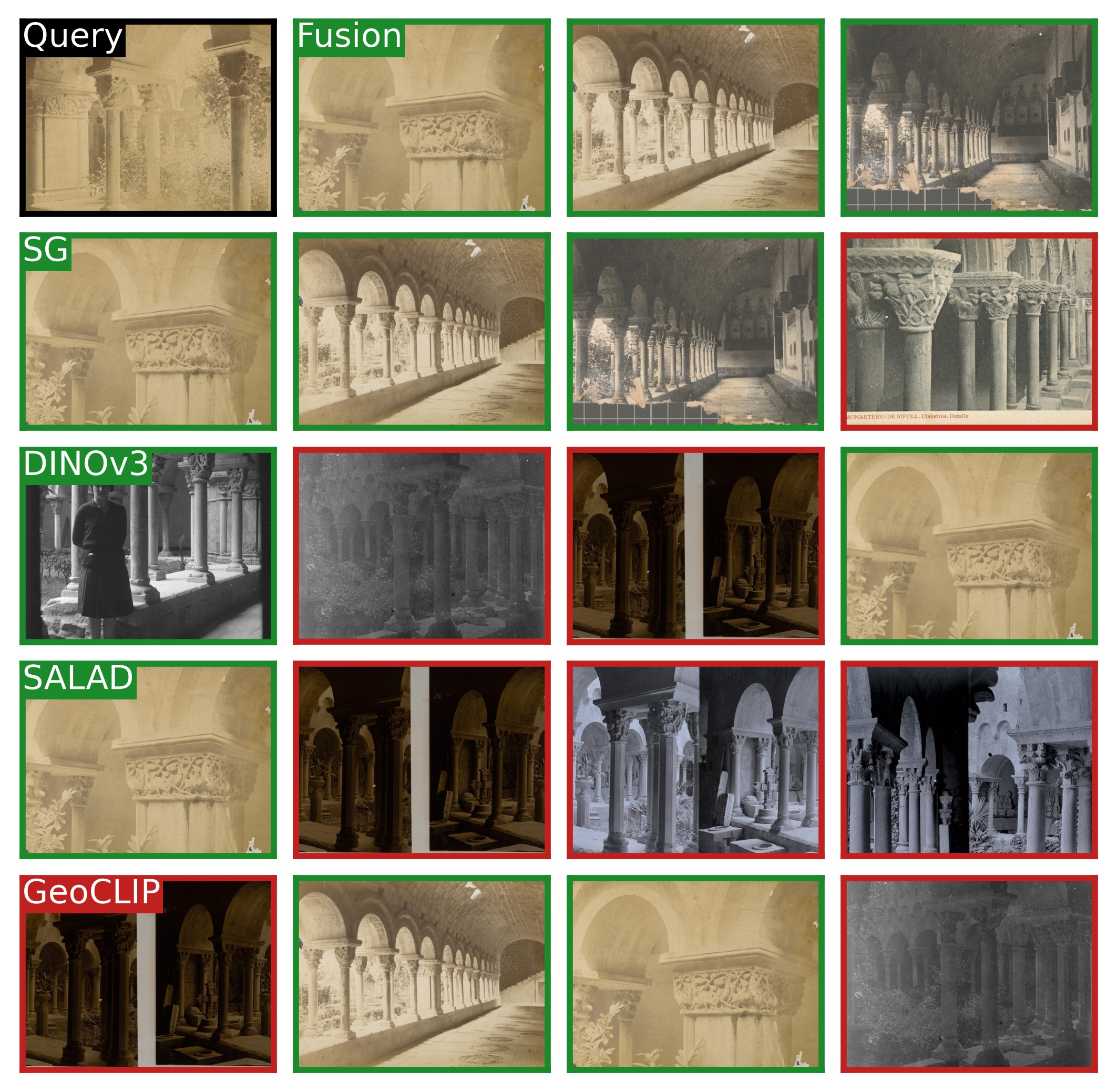}
\captionof{figure}{Query (top left) with the top 3 results of RRF, and the top 4 of each zero-shot model. Green border: same place, red border: different place.}
\label{fig:examples}
\end{minipage}
\end{table}

\paragraph{Complementarity.}
Table~\ref{tab:main} reports mAP and failure recovery rate for every baseline model, zero-shot~(ZS) and fine-tuned~(FT).
On three of the four datasets, about half or more of every model's failures are fixed by features from another model~($R_m$ in 47--78\%), supporting our hypothesis that these model categories produce complementary features.
On SalvanyBuildings, the failure recovery rate is lower~(25--42\%), likely because many places have just one exterior and one interior image, so each query's only match differs strongly in viewpoint and setting.
SuperGlobal tends to fail by matching queries to images on tone or contrast rather than content, which we hypothesise is because of image distortions specific to historical photographs that are absent from these models' training data.

\paragraph{Fine-tuning.}
Fine-tuning on \emph{wikidata-heritage} improves DINOv3 on every archive (+2.6 to +5.1 mAP), does nothing for SuperGlobal and mostly hurts SALAD.
Our fine-tuning dataset has a European-centric bias (84\% in Europe) and yet, the archive that gains the most from fine-tuning is GermanColonial which has a majority of non-European places.
This supports the idea that fine-tuning as implemented here teaches general features for matching buildings rather than features tied to where they are.
We also see that fine-tuned DINOv3 comes within 0.5 mAP of zero-shot SuperGlobal on average on all four benchmark sets, so a general-purpose foundation model fine-tuned on modern photographs of similar places is competitive with a purpose-built model.

\paragraph{Fusion, Distillation and Synthetic Ageing.}
RRF fusion of the fine-tuned models improves over the best baseline on all four archives (+1.6 to +2.2 mAP).
Fusion is useful even without fine-tuning (+1.1 to +2.7 mAP).
Distillation gains, with or without fine-tuning, are not as consistent with gains only on a single archive.
Distillation improves DINOv3 over fine-tuning alone on three of four archives (+1.3 to +3.4 mAP), and over zero-shot DINOv3 on all four (+3.8 to +8.6).
Fine-tuning gains appear not to accumulate reliably on top of fusion or distillation gains, suggesting that pooling multiple features already provides the information that fine-tuning can.
Synthetic ageing for fine-tuning data also does not seem to add much.
The finding that the best performing fusion is one without SALAD could be because vision foundation models have been shown to be competitive on VPR benchmarks~\cite{izquierdo2024salad} and might supersede any useful features captured by it.
% The method followed here has limitations left for future work.
% The fusion weights were grid-searched on a single split rather than cross-validated, with a coarse grid, and the RRF constant was fixed at its default of 60; all results come from a single run.
% Distillation is similarly under-explored: we tried a small set of mechanisms and only  distilled into DINOv3 with the last two transformer blocks unfrozen.

\section{Conclusions}
\label{sec:conclusion}

Instance retrieval models, trained and evaluated on modern landmark photographs, perform significantly worse on historical archives.
We tested whether visual place recognition, geolocation and foundation models are better, and whether their strengths can be combined, and contribute \begin{inparaenum}[(1)]
\item empirical evidence that the four categories of place-matching models that we consider have complementary strengths,
\item an evaluation of two ways to exploit this complementarity: reciprocal rank fusion~(RRF) and distillation, finding that RRF gives consistent gains over individual models, and
\item a negative result that synthetic historical ageing of fine-tuning images seems to have little effect on retrieval performance.
\end{inparaenum}

% Future Work
% Future work could try collecting a larger dataset of historical photos for model fine-tuning. The range of training methods explored could be expanded as mentioned earlier. A systematic failure analysis, annotating failure types such as interior/exterior pairs and degree of photographic distortion could test whether the patterns we observed hold more generally.
% Future work should run a finer, cross-validated search over the fusion weights and RRF constant, which we only grid-searched coarsely on a single split, and broaden the distillation recipe beyond the single student we tried, for instance by unfreezing more of the backbone or testing other mechanisms and teacher combinations.
Future work could build a global fine-tuning dataset of historical photographs, explore further models and training strategies, re-rank results with large vision-language models for difficult cases such as interior/exterior pairs, and analyse failures systematically to test whether our observations hold more generally.

\begin{credits}
\subsubsection{\ackname}
{\sloppy This work was mainly supported by the Deutsche Forschungsgemeinschaft (DFG, German Research Foundation), project number: 531013489 (VABiKo).\par}
\end{credits}

\bibliographystyle{splncs04}
\bibliography{refs}

\end{document}